\documentclass[aps,pra,twocolumn,superscriptaddress,amsmath,reprint]{revtex4-2}

\usepackage{graphicx}
\usepackage{amssymb}
\usepackage{gensymb}
\usepackage{footmisc}
\usepackage{booktabs}
\usepackage{multirow}
\usepackage[colorlinks,urlcolor=blue,citecolor=blue,linkcolor=blue]{hyperref}
\usepackage{color}

\newcommand{\ot}{\omega t}
\usepackage{placeins}
\usepackage{xcolor}
\usepackage{soul}
\usepackage{verbatim}
\usepackage{xspace}
\newcommand{\In}{\textit{In}\xspace}
\newcommand{\InOut}{\textit{In-Out}\xspace}
\usepackage{diagbox}
\usepackage[percent]{overpic}
\newcommand{\tv}{t_{\mathsf{v}}}

\newcommand{\td}{t_{\mathsf{d}}}

\begin{document}

\title{Floquet engineering of a crosslinked two-leg ladder by dual-mode lattice modulation}

\author{Dalmin Bae}
\affiliation{Korea Research Institute of Standards and Science, Daejeon 34113, Korea}

\author{Yunheung Song}
\affiliation{Korea Research Institute of Standards and Science, Daejeon 34113, Korea}

\author{Jeong Ho Han}
\email{jeongho.han@kriss.re.kr}
\affiliation{Korea Research Institute of Standards and Science, Daejeon 34113, Korea}

\author{Jongchul Mun}
\email{jcmun@kriss.re.kr}
\affiliation{Korea Research Institute of Standards and Science, Daejeon 34113, Korea}

\date{\today}

\begin{abstract}
We experimentally investigate a Floquet-engineered crosslinked two-leg ladder based on dual-mode modulation of a one-dimensional optical lattice loaded with a Bose-Einstein condensate.
Amplitude and phase modulation near the $s$--$d$ band resonance induce distinct vertical and diagonal interleg couplings between the Bloch bands, respectively.
We characterize these coupling channels independently by measuring the modulation-strength dependence of the interband population transfer.
We also control the relative phase between the two Floquet coupling channels, the complex phase of the diagonal interleg coupling, and observe the resulting phase-dependent momentum asymmetry.
We further investigate adiabatic loading into the engineered Floquet bands and assess the experimental feasibility of geometrical pumping.
Our results establish an experimental route to engineer crosslinked Floquet ladder Hamiltonians with tunable interleg couplings and provide a basis for exploring geometrical transport in driven optical lattices.
\end{abstract}

\pacs{XX.XX.XX}
\maketitle

\section{Introduction}

Floquet engineering provides a versatile approach to designing effective Hamiltonians by renormalizing system parameters through periodic driving, enabling access to exotic quantum phenomena beyond those available in static systems~\cite{Goldman.PRX.2014,Oka.ARCM.2019}. Ultracold atoms in shaken optical lattices provide an ideal platform for implementing this approach owing to the high degree of tunability of lattice-driving protocols~\cite{Weitenberg.NPhys.2021,Eckardt.RMP.2017}. In particular, periodic lattice shaking has enabled coherent manipulation of complex tunneling phases~\cite{Struck.PRL.2012}, density-dependent gauge fields~\cite{Meinert.PRL.2016,Clark.PRL.2018,Goerg.NPhys.2019,Yao.Nature.2022}, and band structures~\cite{Weinberg.PRA.2015,Niu.Optica.2015,Parker.NPhys.2013,LiChung.PRL.2015,Song.NPhys.2022}, as well as the realization of topological Hamiltonians such as the Haldane model~\cite{Jotzu.Nature.2014, Flaeschner.Science.2016}. Moreover, Floquet engineering has been extended to synthetic ladder systems, where internal or external degrees of freedom serve as artificial lattice sites. A paradigmatic example is the Creutz ladder, a crosslinked two-leg ladder threaded by an effective magnetic flux, which has been realized using a multifrequency driving scheme~\cite{Kang.NJP.2020}. In this system, the two legs are formed by the lowest two Bloch bands of the lattice, while the crosslinks arise from complex next-nearest-neighbor hopping, which plays a key role to access topological band structures~\cite{Hugel.PRA.2014}.

Recently, an alternative route to create a tunable crosslinked two-leg ladder based on dual-mode resonant driving of a one-dimensional (1D) optical lattice was proposed in~\cite{Bae.PRR.2024}.
In this approach, simultaneous amplitude and phase modulation of the lattice near the \textit{s}--\textit{d} interband resonance generates two distinct coupling channels between the orbital bands. Amplitude modulation (AM) produces on-site coupling, whereas phase modulation (PM) induces crosslinked coupling mediated by an intermediate \textit{off-resonant} band. The relative phase between AM and PM determines the complex phase of this crosslinked coupling. The resulting effective Hamiltonian corresponds to a crosslinked two-leg ladder and is expected to exhibit nontrivial topological properties, including \textit{PT}-symmetric phases and charge pumping under adiabatic cycling of the driving parameters. Despite this theoretical effort, the dual-mode driving scheme has yet to be experimentally demonstrated.

In this work, we experimentally implement the dual-mode driving scheme proposed for a crosslinked two-leg ladder in a 1D optical lattice. We independently characterize the two interband coupling channels induced by amplitude and phase modulation. When both modulations are applied simultaneously, we probe the complex phase of the interleg coupling by measuring the relative-phase dependence of the momentum asymmetry. Furthermore, we investigate adiabatic loading into the Floquet-engineered bands and assess the feasibility of geometrical pumping in this system. Our results provide an experimental basis for future studies of Floquet-engineered ladder systems.

The remainder of this paper is organized as follows.
Section~\ref{sec:model} reviews the driven-lattice model and the effective Hamiltonian.
Sec.~\ref{sec:exper} describes the experimental implementation of dual-mode driving.
Section~\ref{sec:result} presents the experimental characterization of the interleg couplings, the phase-dependent momentum asymmetry, and adiabatic loading into the Floquet bands.
Sec.~\ref{sec:pump} discusses geometrical pumping and the associated experimental limitations.
Finally, Sec.~\ref{sec:concl} summarizes the results and provides an outlook.

\section{Theoretical model}\label{sec:model}

Let us consider a noninteracting atom in a driven 1D optical lattice potential,
\begin{equation}
    V_{\rm lat}(x,t) = V_{L}(t) \sin^2\left(\frac{\pi}{a}x - \phi(t)\right),
\end{equation}
where $V_{L}(t)$ and $\phi(t)$ denote the time-dependent amplitude and phase of the lattice potential, respectively, and $a$ is the lattice constant.
In a reference frame comoving with the driven lattice, we consider dual-mode resonant driving of the form
\begin{equation}
\begin{split}
    V_L(t) =& \; [1+\lambda_0 \cos(\ot)]V_0, \\
    \phi(t) =& \; \phi_0 \cos(\ot+\varphi),
\end{split}
\end{equation}
with the driving frequency $\omega$ chosen near the energy gap between the two Bloch bands $s$ and $d$. In this regime, the dynamics is dominated by resonant coupling between the $s$ and $d$ bands.
After adiabatically eliminating the off-resonant bands and performing a high-frequency expansion, the system can be described by a time-independent effective Hamiltonian~\cite{Bae.PRR.2024}.
Restricting the Hilbert space to the $\{s,d\}$ band subspace, the resulting effective Hamiltonian is

\begin{eqnarray}\label{eq:ladder}
    H_{\rm eff}(k) =
    &&\left[\frac{\hbar\delta'}{2} + 2t'_{-}\cos(ka)\right]\sigma_z
    + \tv\sigma_x \nonumber \\
    && + \, 2\td\sin(ka)\Big[\sin(\varphi)\sigma_x + \cos(\varphi)\sigma_y\Big],
\end{eqnarray}
where $\delta'$ and $t'_{-}$ represent the detuning from the $s$--$d$ band resonance and the hopping parameter, respectively.
$k$ is the quasimomentum, and the coupling amplitudes between the $s$ and $d$ bands are given by $\tv$ and $\td$.
$\sigma_{x,y,z}$ are the Pauli matrices acting in the $\{s,d\}$ band subspace.
A detailed derivation of the effective Hamiltonian is provided in~\cite{Bae.PRR.2024}.

\begin{figure}[t]
    \centering
    \includegraphics[width=\columnwidth]{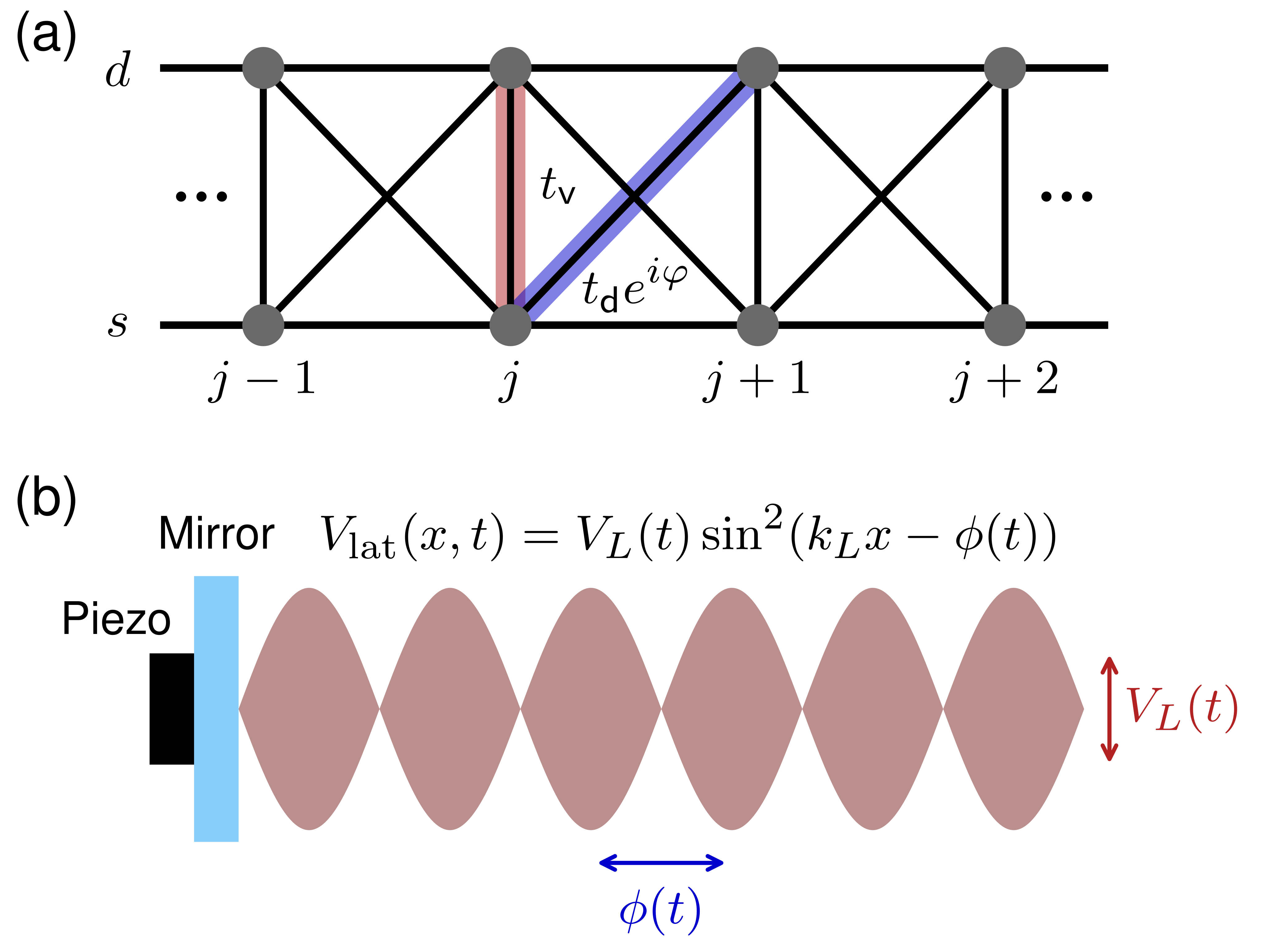}
    \caption{
    Schematic illustration of the system.
    (a) Two-leg ladder representation of the effective Hamiltonian, where the $s$ and $d$ bands form the two legs of the ladder.
    AM generates the vertical interleg coupling $\tv$, while PM induces the diagonal coupling $\td e^{i\varphi}$ between neighboring sites.
    (b) Experimental implementation of the driven optical lattice.
    The lattice potential $V_{\rm lat}(x,t)=V_L(t)\sin^2(k_L x-\phi(t))$ is modulated through the lattice depth $V_L(t)$ (AM) and the phase $\phi(t)$ (PM), where the phase modulation is realized by moving a retroreflecting mirror mounted on a piezo actuator.
    }
    \label{fig:schematic}
\end{figure}

In this representation, the two bands form the legs of a ladder [Fig.~\ref{fig:schematic}(a)], where $\tv$ and $\td$ correspond to the vertical and diagonal interleg couplings, respectively.
The vertical coupling is proportional to the amplitude-modulation strength, whereas the diagonal coupling depends nonlinearly on the phase-modulation strength:
\begin{equation}\label{eq:coupling_strength}
\begin{split}
    \tv &\propto \lambda_0 \\
    \td &\propto \phi_0^2J_1(\kappa \,\phi_0),
\end{split}
\end{equation}
where $J_1$ is the first-order Bessel function of the first kind
and $\kappa$ is a dimensionless factor determined by the lattice
parameters and the driving frequency~\cite{Bae.PRR.2024}.
To make the phase structure of the diagonal coupling explicit, we introduce $\sigma_\pm=(\sigma_x\pm i\sigma_y)/2$ and rewrite the last term in Eq.~(\ref{eq:ladder}) as
\begin{equation}\label{eq:complex}
    2\td\sin(ka)\left[-i e^{i\varphi}\sigma_+ + i e^{-i\varphi}\sigma_-\right],
\end{equation}
which shows that the relative drive phase $\varphi$ sets the complex phase of the diagonal interleg coupling.

\section{Experimental setup}\label{sec:exper}

We begin with adiabatically loading a pure Bose-Einstein condensate of $^{174}$Yb atoms in the lowest Bloch band of a 1D optical lattice. The condensate typically contains $N\approx3\times10^4$ atoms and the lattice is formed by a pair of counterpropagating laser beams with wavelength $\lambda = 1080$~nm, corresponding to a lattice spacing $a = \lambda/2 = 540$~nm. The lattice depth is set to $V_0 = 10\,E_R$, where $E_R = (\hbar k_L)^2 / 2m$ is the recoil energy with $k_L = \pi/a$.
% At this lattice depth, the $s$--$d$ energy gap at $k=0$ is $\hbar\omega_{sd}\approx\hbar\,(2\pi\times8~\mathrm{kHz})$.
To characterize the interleg couplings, we drive the lattice at a fixed frequency of $\omega/2\pi=8$~kHz, close to the $s$--$d$ resonance at $k=0$ for this lattice depth.
Further details of the experimental apparatus and atom preparation procedure can be found in~\cite{Lee.PRA.2015}.

We implement dual-mode driving by independently controlling the amplitude and phase of the lattice potential, as illustrated in Fig.~\ref{fig:schematic}(b).
AM is realized by modulating the intensity of the lattice beam, which periodically changes the lattice depth $V_L(t)$.
PM is implemented by periodically displacing the lattice potential through a controlled phase shift $\phi(t)$ between the counterpropagating lattice beams.
Experimentally, this phase shift is generated by modulating the position of a retroreflecting mirror mounted on a piezoelectric actuator, which is calibrated using a Michelson-type interferometer.
% For the measurements described in Secs.~\ref{subsec:links} and~\ref{subsec:phase}, we fix the driving frequency at $\omega/2\pi=8$~kHz.
The relative phase between the AM and PM drives is actively controlled, allowing us to tune the complex phase of the diagonal coupling, which is essential in the effective ladder Hamiltonian of Eq.~(\ref{eq:ladder}).

\section{Results}\label{sec:result}

\subsection{Magnitude of interleg coupling}\label{subsec:links}

\begin{figure}[t]
    \centering
    \includegraphics[width=\columnwidth]{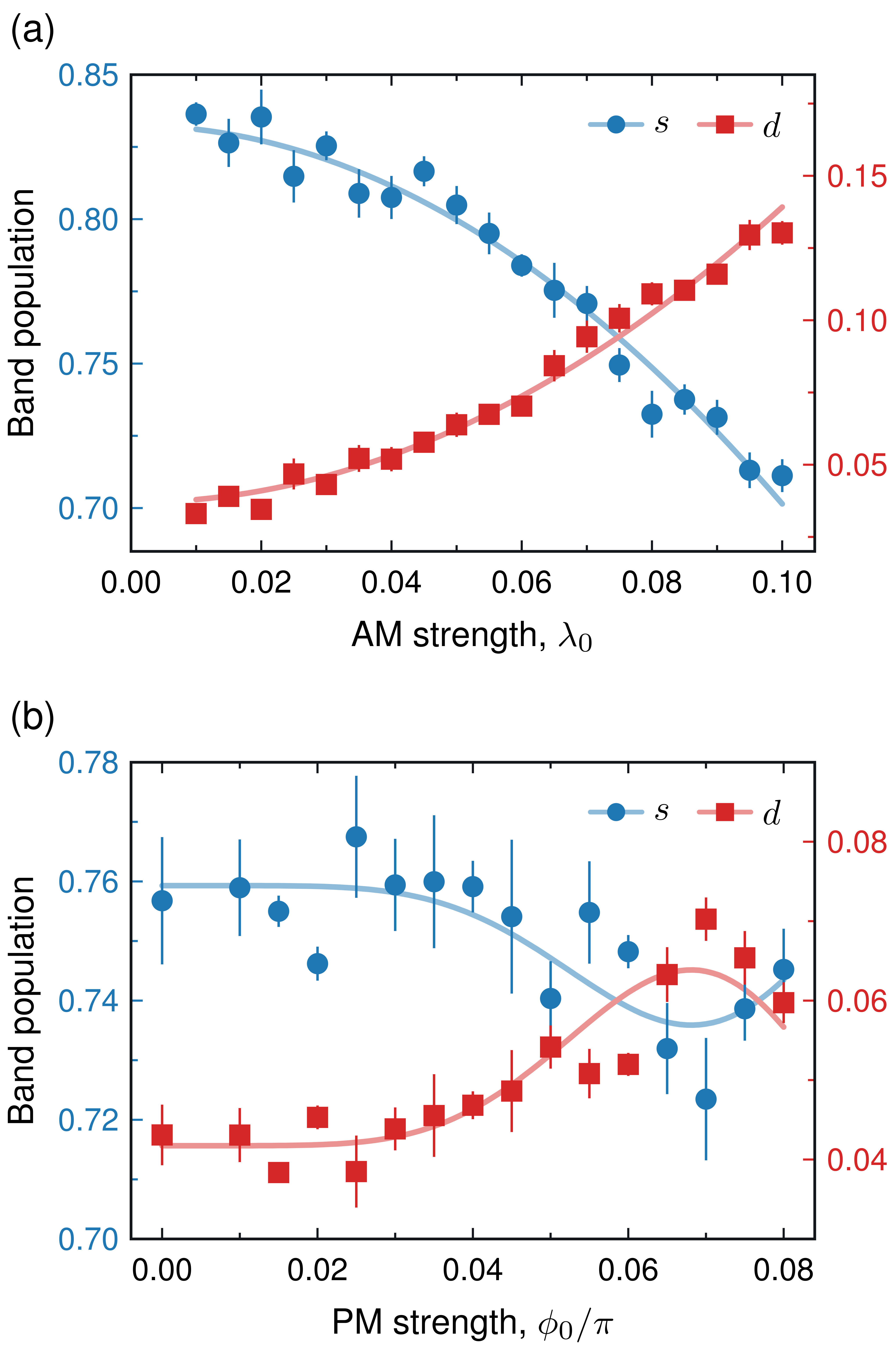}
    \caption{
    Modulation-strength dependence of interband population transfer.
    (a) Band populations as functions of the AM strength $\lambda_0$ after $1$~ms of modulation.
    (b) Band populations as functions of the PM strength $\phi_0$ after $1$~ms of modulation.
    In both panels, the populations of the $s$, $p$, and $d$ bands are normalized to sum to unity.
    The $s$- and $d$-band populations are shown in blue and red, respectively, using the left and right vertical axes.
    Data points represent experimental measurements.
    The solid curves for the $s$ and $d$ bands are fits to the modulation-strength dependence.
    }
    \label{fig:links}
\end{figure}

We first investigate the AM-induced vertical interleg coupling $\tv$ in Eq.~(\ref{eq:ladder}).
We prepare atoms in the \textit{s} band and apply AM for $1$~ms at various modulation strengths.
We then ramp the lattice depth to zero over $0.8$~ms for band mapping and measure the band populations by absorption imaging after $6$~ms of time of flight.
Figure~\ref{fig:links}(a) shows the band populations in the \textit{s} and \textit{d} bands as functions of the AM strength $\lambda_0$.
Here, the band populations are normalized to the total population in the \textit{s}, \textit{p}, and \textit{d} bands.
As the modulation strength increases, the \textit{s}-band population decreases, while the \textit{d}-band population increases, indicating enhanced interband coupling.
The \textit{p}-band population changes relatively little over this strength range, consistent with the predominantly \textit{s}--\textit{d} character of the AM-induced coupling.
For AM alone ($\td=0$), the effective ladder model given in Eq.~(\ref{eq:ladder}) gives the following transition probability during the initial stage of population transfer:
\begin{equation}\label{eq:am_initial_transfer}
P_{\mathrm{AM}}(k,\tau)\simeq\left(\frac{\tv\tau}{\hbar}\right)^2,
\end{equation}
where $\tau$ is the modulation duration.
Because $\tv\propto\lambda_0$~[Eq.~(\ref{eq:coupling_strength})], this expression predicts a quadratic dependence on the AM strength at a fixed modulation duration, consistent with the behavior of band populations in Fig.~\ref{fig:links}(a).
We therefore fit the \textit{s}- and \textit{d}-band populations independently using $P_\alpha=A_\alpha\lambda_0^2+B_\alpha$, where $\alpha\in\{s,d\}$ and $A_\alpha$ and $B_\alpha$ are fitting parameters.
The fits yield $A_s=-13.1 \pm 0.54$ and $A_d=10.2 \pm 0.34$, where the uncertainties are standard errors from unweighted least-squares fits.
Both coefficients are smaller in magnitude than the estimated value from the effective ladder model $|A|=28.4$.

This estimate neglects the effect of detuning during the pulse.
At a fixed drive frequency, the dispersion of the $s$ and $d$ bands gives rise to a range of detunings across the occupied quasimomenta, suppressing transfer from off-resonant states during the $1$-ms pulse. 
To estimate this reduction, we average the weak-drive transition probability over the initial quasimomentum distribution. 
Within the rotating-wave approximation, this gives
\begin{equation}\label{eq:am_finite_pulse}
\begin{split}
\overline{P}_{\mathrm{AM}}
&\simeq \lambda_0^2 \int_{-k_L}^{k_L} dk\, f(k)
  \left|\frac{M_{sd}(k)\tau}{2\hbar}\right|^2 \\
&\qquad \times \mathrm{sinc}^2\!\left[
  \frac{\delta_{sd}(k)\tau}{2}\right],
\end{split}
\end{equation}
where $f(k)$ is the normalized initial quasimomentum distribution and $M_{sd}(k)=\langle d,k|V_{\mathrm{stat}}|s,k\rangle$ is the AM matrix element between static Bloch states for $V_{\mathrm{stat}}(x)=V_0\sin^2(k_Lx)$. 
The detuning is $\delta_{sd}(k)=[E_d(k)-E_s(k)]/\hbar-\omega$, where $E_\alpha(k)$ is the static dispersion of band $\alpha$. 
The sinc factor reduces the contribution of off-resonant states while preserving the quadratic dependence on $\lambda_0$.
Using the undriven distribution to estimate $f(k)$ (see Appendix~\ref{app:pumping_protocol}),
we obtain $\overline{P}_{\mathrm{AM}} \simeq 12.5\lambda_0^2$.
The resulting coefficient is close to the fitted magnitudes, suggesting that quasimomentum-dependent detuning during the pulse accounts for much of the difference from the short-time estimate.

Next, we investigate the diagonal interleg coupling $\td$ in Eq.~(\ref{eq:ladder}), which arises from PM of the lattice.
To probe this coupling, we apply PM for a fixed duration of $1$~ms at various modulation amplitudes and measure the populations in the \textit{s} and \textit{d} bands after the drive.
Figure~\ref{fig:links}(b) shows the corresponding band populations as functions of the PM strength $\phi_0$.
For PM alone ($\tv=0$), the transition probability during the initial stage of population transfer is
\begin{equation}\label{eq:pm_initial_transfer}
P_{\mathrm{PM}}(k,\tau)\simeq
\left[\frac{2\td\sin(ka)\tau}{\hbar}\right]^2,
\end{equation}
where $\tau$ is the modulation duration.
Because $\td \propto \phi_0^2J_1(\kappa \, \phi_0)$~[Eq.~(\ref{eq:coupling_strength})], the transition probability depends on both quasimomentum $k$ and the PM strength $\phi_0$.
For the experimental parameters used here, $\kappa \simeq -12.78$~\cite{Bae.PRR.2024}.
Guided by this dependence, we fit the \textit{s}- and \textit{d}-band populations using
$P_\alpha(\phi_0) = 
A_\alpha
\left[\phi_0^2 J_1(\kappa \, \phi_0) \right]^2
+B_\alpha$,
where $\alpha\in\{s,d\}$.
The \textit{d}-band response exhibits a nonmonotonic dependence on the PM strength, with a local peak near $\phi_0/\pi=0.07$, where the \textit{s}-band population reaches a minimum.
This behavior is consistent with the Bessel-function dependence of the effective PM-induced coupling.
The \textit{p}-band population changes relatively little
over this range.

\begin{figure}[!t]
    \centering
    \includegraphics[width=\columnwidth]{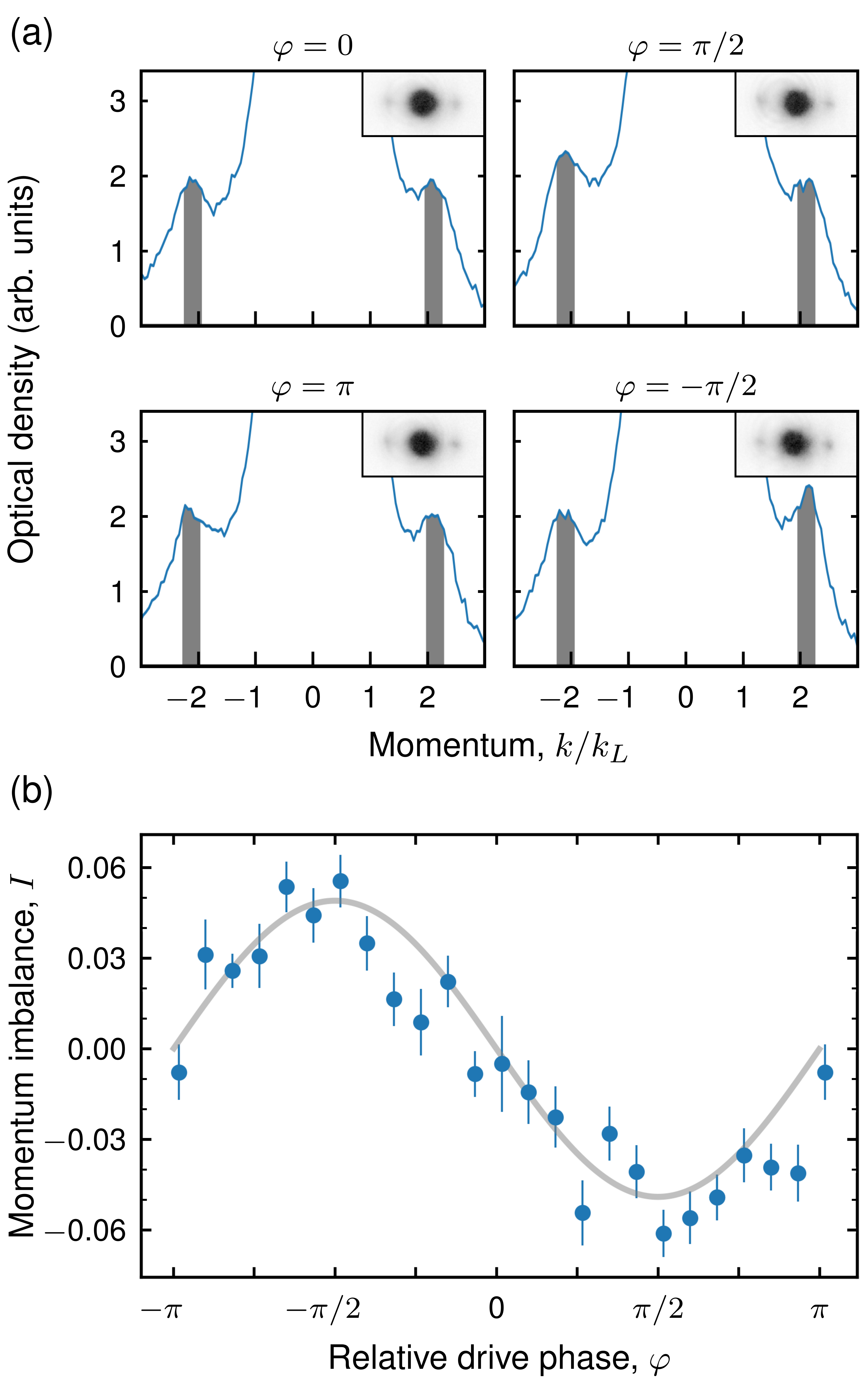}
    \caption{
    Phase-controlled momentum asymmetry under simultaneous amplitude and phase modulation.
    (a) Momentum distributions for the relative drive phases $\varphi=0$, $\varphi=\pi/2$, $\varphi=\pi$, and $\varphi=-\pi/2$, obtained by projecting the band-mapped absorption images onto the $k$ axis.
    The insets show the corresponding absorption images.
    The gray-shaded regions indicate the integration intervals $2\le k/k_L\le2.4$ and $-2.4\le k/k_L\le-2$.
    (b) Momentum imbalance $I$ between the side peaks near $|k/k_L|=2$ as a function of $\varphi$.
    The imbalance is defined as $I=(N_+-N_-)/(N_++N_-)$, where $N_+$ and $N_-$ are the atom numbers integrated over the positive- and negative-momentum gray-shaded regions in (a), respectively.
    Blue circles show the experimental data, and the solid curve represents a sinusoidal fit.
    The observed phase dependence is consistent with the effective ladder model, in which the relative drive phase controls the complex phase of the diagonal interleg coupling.
    }
    \label{fig:asym}
\end{figure}

\subsection{Complex phase of interleg coupling}\label{subsec:phase}

In the effective ladder Hamiltonian [Eq.~(\ref{eq:ladder})], the vertical and diagonal interleg couplings provide two Floquet coupling channels.
Tuning the relative phase between these channels is equivalent to controlling the complex phase of the diagonal interleg coupling [Eq.~(\ref{eq:complex})].
Having characterized the AM- and PM-induced interleg couplings separately, we now apply both modulations simultaneously to probe this phase by measuring the momentum imbalance as a function of the relative drive phase $\varphi$.
The squared magnitude of the interleg matrix element is then
\begin{equation}\label{eq:interleg_coupling_magnitude}
\begin{split}
\left|\langle s|H_{\rm eff}(k)|d\rangle\right|^2
={}&\tv^2+4\td^2\sin^2(ka)\\
&+4\tv\td\sin(ka)\sin(\varphi).
\end{split}
\end{equation}
The last term arises from interference between the two transition amplitudes.
It is odd in quasimomentum and varies sinusoidally with the relative drive phase.
During the initial stage of population transfer, the transition probability is proportional to the squared matrix element.
For an initially symmetric quasimomentum distribution, the interference term therefore gives rise to a phase-dependent imbalance between the populations transferred at $k$ and $-k$.

Figure~\ref{fig:asym}(a) shows the momentum distributions of the atoms along the lattice direction for various values of $\varphi$.
For each value of $\varphi$, we apply AM and PM simultaneously for $5$~ms with $\lambda_0=0.05$ and $\phi_0/\pi=0.1$.
We then measure the band-mapped momentum distribution
after $6$~ms of time of flight.
The central peak corresponds to atoms remaining in the \textit{s} band, while the side peaks near $|k/k_L|=2$ correspond to population transferred to the \textit{d} band.
A clear phase-dependent asymmetry is observed between the positive- and negative-momentum components, consistent with interference between the transition amplitudes associated with the vertical and diagonal interleg couplings.

To quantify this phase-dependent asymmetry, we integrate the atom numbers over the gray-shaded regions in Fig.~\ref{fig:asym}(a), defined by $2\le k/k_L\le2.4$ and $-2.4\le k/k_L\le-2$.
Denoting the atom numbers in the positive- and negative-momentum regions by $N_+$ and $N_-$, respectively, we define the measured imbalance as
\begin{equation}\label{eq:measured_imbalance}
I=\frac{N_+-N_-}{N_++N_-}.
\end{equation}
Within the effective ladder model given in Eq.~(\ref{eq:ladder}), the imbalance between populations transferred at opposite quasimomenta is approximately given during the initial stage of population transfer by
\begin{equation}\label{eq:momentum_resolved_imbalance}
\mathcal{I}(|k|)\simeq
\left(
\frac{4\tv\td\sin(|ka|)}
{\tv^2+4\td^2\sin^2(|ka|)}
\right)\sin(\varphi).
\end{equation}
Here, $\mathcal{I}(|k|)$ describes the imbalance at a pair of opposite quasimomenta, while $I$ in Eq.~(\ref{eq:measured_imbalance}) is calculated from the integrated side-peak populations.
Figure~\ref{fig:asym}(b) shows the measured imbalance $I$ as a function of $\varphi$.
We fit the data with $I=I_0\sin(\varphi)$, and the observed sinusoidal phase dependence is consistent with that of $\mathcal{I}(|k|)$.
This supports the effective description in which the relative drive phase controls the complex phase of the diagonal interleg coupling.
Together with the separate characterization of the AM- and PM-induced couplings in Sec.~\ref{subsec:links}, this observation provides experimental evidence for the effective Hamiltonian in Eq.~(\ref{eq:ladder}).

\begin{figure}[t]
    \centering
    \includegraphics[width=\columnwidth]{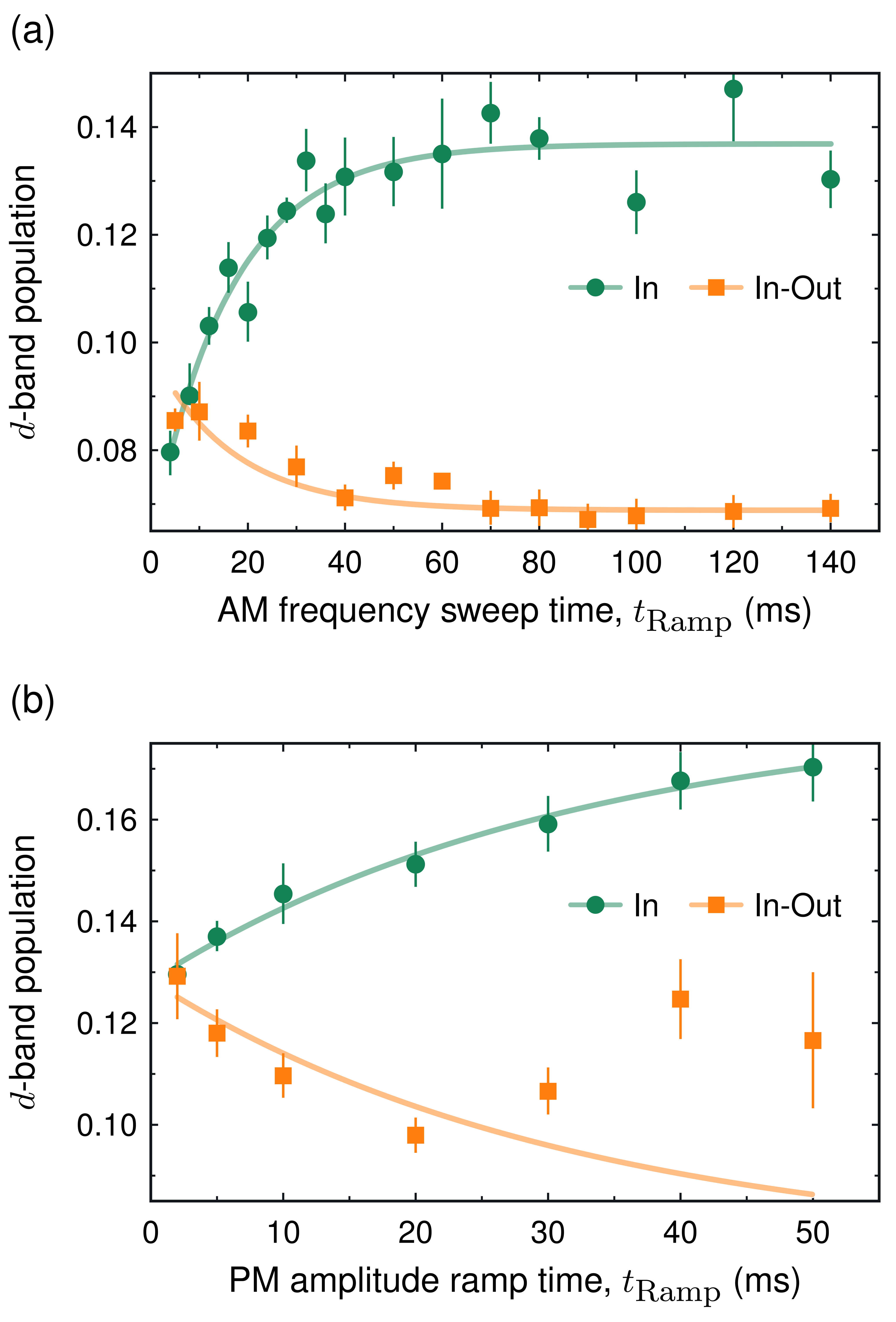}
    \caption{
    Adiabatic loading into the Floquet ladder band.
    In both panels, green circles and orange squares represent the measured $d$-band populations for the \In and \InOut sequences, respectively.
    The light green and light orange curves are empirical fits shown as guides to the eye.
    (a) $d$-band population as a function of the AM frequency-sweep duration $t_{\mathrm{Ramp}}$.
    As the ramp time increases, the population obtained from the \In sequence approaches a saturated value, while the population remaining after the \InOut sequence decreases, consistent with reversible adiabatic loading.
    (b) $d$-band population as a function of the PM amplitude-ramp duration $t_{\mathrm{Ramp}}$ at a fixed PM frequency of $8$~kHz.
    The $d$-band population again increases with ramp time for the \In sequence, while the \InOut data exhibit weak nonmonotonic behavior.
    This behavior may reflect competition between nonadiabatic excitations during fast ramps and heating or decoherence during longer modulation sequences.
    }
    \label{fig:loading}
\end{figure}

\subsection{Floquet band loading}\label{subsec:loading}

Finally, we investigate the adiabatic loading of atoms into the Floquet-engineered orbital bands.
Starting from atoms prepared in the lowest Bloch band of the static lattice, we vary the lattice-driving parameters and measure the resulting band populations using band mapping.
To characterize the adiabaticity of the loading process, we employ the \In and \InOut protocols~\cite{Minguzzi.PRL.2022}.
In the \In sequence, the population is measured after the forward loading ramp.
In the \InOut sequence, the forward ramp is followed by a reverse ramp that returns the system to the original static lattice.
Under reversible adiabatic loading, atoms transferred to the Floquet band during the forward ramp return to the initial Bloch band during the reverse ramp.

For AM loading, the modulation strength is first raised to its target value within $1$~ms and then held constant, while the modulation frequency is swept from $1$ to $8$~kHz over a variable duration $t_{\mathrm{Ramp}}$.
Figure~\ref{fig:loading}(a) shows the measured \textit{d}-band population as a function of this frequency-sweep duration.
The \In sequence exhibits a gradual increase in the \textit{d}-band population and eventually approaches a saturated value.
For the \InOut sequence, the residual \textit{d}-band population decreases for sufficiently slow sweeps, consistent with reversible adiabatic loading.

The frequency sweep traverses an avoided crossing in the Floquet spectrum, allowing the loading dynamics to be interpreted in terms of a Landau-Zener process. The characteristic Landau-Zener timescale is given by $\tau_{\mathrm{LZ}}=\Delta\nu/[\pi^2(\Delta_F/h)^2]$, where $\Delta_F$ is the minimum Floquet gap and $\Delta\nu$ is the frequency-sweep range~\cite{Minguzzi.PRL.2022}.
For the sweep range $\Delta\nu=7$~kHz, the gap estimate gives $\tau_{\mathrm{LZ}}\simeq72$~ms, close to the experimentally observed characteristic loading time of about $70$~ms.

For PM loading, the AM preparation is followed by a ramp of the PM amplitude from $0$ to $0.1\pi$ over $t_{\mathrm{Ramp}}$, with the PM frequency fixed at $8$~kHz.
Figure~\ref{fig:loading}(b) shows the corresponding $d$-band population as a function of the PM amplitude-ramp duration.
The \In sequence again shows increasing population with ramp time, with a characteristic loading time of about $50$~ms.
Because this stage varies the PM amplitude at a fixed frequency, it does not correspond to a simple frequency-sweep Landau-Zener passage.
The inverse minimum instantaneous Floquet gap provides a rough reference timescale, $\tau_{\mathrm{gap}}=h/\Delta_F\simeq28$~ms, which is of the same order as the observed loading time.
The \InOut sequence exhibits weak nonmonotonic behavior, consistent with competition between nonadiabatic excitations during fast ramps and heating or decoherence during longer modulation sequences.
The complete timing sequences are provided in Appendix~\ref{app:loading}.

\section{Discussion}\label{sec:pump}

The characterization of the AM- and PM-induced interleg couplings, together with the observed phase-dependent momentum asymmetry, supports the effective description of the driven lattice as a crosslinked two-leg ladder.
The tunability of these couplings is an ingredient in realizing geometrical pumping by slowly varying the modulation parameters over a cycle.
For a condensate, the geometrical displacement depends on the occupied quasimomentum distribution and is generally not quantized~\cite{Lu.PRL.2016}.
We examine several key conditions for implementing such pumping in this system, focusing on the initial quasimomentum distribution, condensate stability, and relevant dynamical timescales.

For the pumping protocol considered here, simulations based on the measured initial quasimomentum distribution predict a finite geometrical displacement comparable to that obtained for model distributions with broader quasimomentum widths (see Appendix~\ref{app:pumping_protocol}).
The quasimomentum spread is therefore not expected to be the primary limitation for this protocol.
More stringent constraints arise from modulation-induced heating and dynamical instability (see Appendix~\ref{app:pumping_stability}).
Strong PM leads to a rapid temperature increase, whereas weaker modulation results in substantially reduced heating over the measured interval.
In addition, a driven condensate can become dynamically unstable when occupied quasimomentum states enter regions of negative band curvature, leading to the growth of unstable modes and possible fragmentation of the condensate.
Suppressing heating and avoiding dynamical instability thus favor relatively weak modulation strengths.

A further requirement concerns the timescale separation between the pumping period and the Rabi oscillation periods associated with the interleg couplings (see Appendix~\ref{app:pumping_timescales}).
For adiabatic pumping, the pumping period must be sufficiently long compared with the characteristic Rabi periods while remaining shorter than the condensate coherence time.
The finite coherence time limits the pumping period, whereas shortening the Rabi periods requires stronger interleg couplings and thus higher modulation strengths, which can enhance heating and dynamical instability.
This competition narrows the experimentally accessible parameter window.
The modulation strengths and pumping period must therefore be chosen jointly to satisfy the timescale requirements while preserving condensate stability.
The pumping protocol and a detailed analysis of these constraints are presented in Appendix~\ref{app:pumping}.

\section{Conclusion}\label{sec:concl}

We engineered the interleg couplings of a crosslinked Floquet two-leg ladder in a driven one-dimensional optical lattice.
Amplitude and phase modulation generated the vertical and diagonal interleg couplings, respectively.
We characterized each coupling separately by measuring interband population transfer as a function of the corresponding modulation strength.
With both drives applied, we tuned the relative phase between the two coupling channels.
The measured momentum imbalance varied sinusoidally with the relative drive phase, consistent with interference between the two channels.
We also investigated adiabatic loading into the Floquet bands.
Finally, we examined the role of the initial quasimomentum distribution and the experimental constraints on geometrical pumping, including modulation-induced heating, dynamical instability, and finite coherence time.
These results support the effective crosslinked Floquet ladder description and provide a basis for exploring geometrical transport in driven optical lattices.

\begin{acknowledgments}
We thank Myeonghyeon Kim and Junyoung Park of Seoul National
University for helpful discussions.
This work was supported by the National Research Foundation
of Korea under Grant Nos.~RS-2023-NR119928 and RS-2025-25464182.
\end{acknowledgments}

\appendix
\section{Detailed Floquet loading protocols}\label{app:loading}\label{app:loading_protocol}

\begin{figure}[t]
    \centering
    \includegraphics[width=\columnwidth]{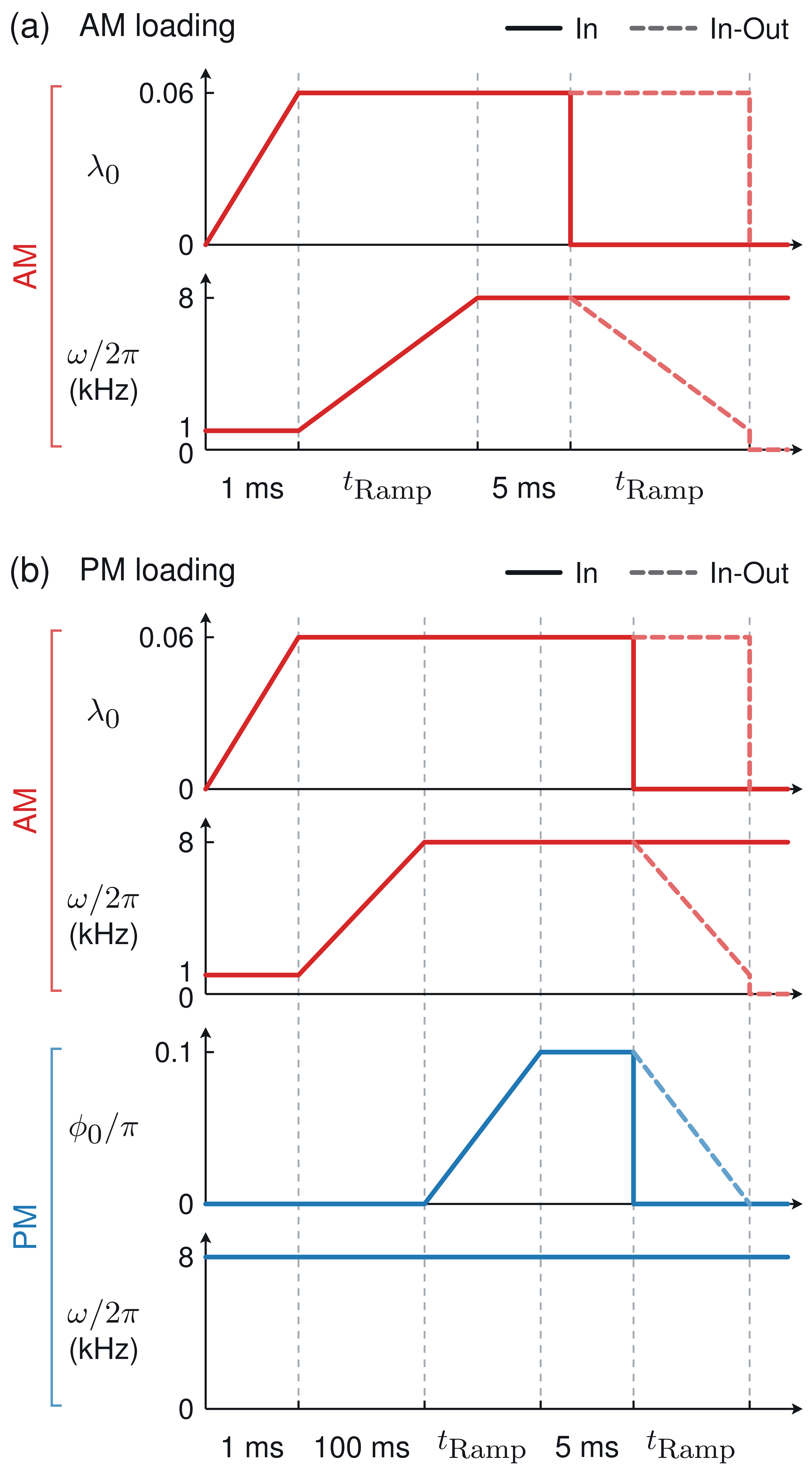}
    \caption{
    Floquet band loading protocols.
    (a) AM \In and \InOut sequences.
    The modulation strength $\lambda_0$ is ramped up within 1~ms and then held constant, while the modulation frequency $\omega/2\pi$ is swept from 1 to 8~kHz over $t_{\mathrm{Ramp}}$.
    For the \InOut sequence, the frequency is subsequently ramped back to 1~kHz and the modulation is turned off.
    (b) PM \In and \InOut sequences.
    The AM part follows a sequence similar to that in (a), while the PM amplitude $\phi_0$ is ramped from 0 to $0.1\pi$ over $t_{\mathrm{Ramp}}$, held, and then ramped back to zero in the \InOut sequence, with the PM frequency fixed at 8~kHz.
    Solid lines denote the \In sequences, and dashed segments indicate the return ramps of the \InOut sequences.
    Red and blue represent AM and PM, respectively.
    }
    \label{fig:loading_protocol}
\end{figure}

Figure~\ref{fig:loading_protocol} shows the complete timing sequences used for the measurements in Fig.~\ref{fig:loading}.
For AM loading, the modulation strength $\lambda_0$ is raised from zero to its target value within $1$~ms and held constant during the frequency sweep.
The sweep begins $1$~ms after the onset of the amplitude ramp and increases the modulation frequency linearly from $1$ to $8$~kHz over $t_{\mathrm{Ramp}}$.
In the \In sequence, the population is measured after the forward sweep.
In the \InOut sequence, the frequency is held at $8$~kHz for $5$~ms and then swept back to $1$~kHz over the same duration $t_{\mathrm{Ramp}}$ before the modulation is turned off.

For PM loading, the AM preparation follows the forward sequence described above, with the AM frequency-sweep duration fixed at $100$~ms.
Once the AM frequency reaches $8$~kHz, the PM amplitude $\phi_0$ is increased linearly from zero to $0.1\pi$ over $t_{\mathrm{Ramp}}$.
The PM frequency remains fixed at $8$~kHz throughout the sequence.
The \In measurement is performed after the forward PM ramp.
For the \InOut sequence, the PM amplitude is held at $0.1\pi$ for $5$~ms and then ramped back to zero over $t_{\mathrm{Ramp}}$.
The AM parameters follow the return sequence shown in Fig.~\ref{fig:loading_protocol}(b).

\begin{figure}[t]
    \centering
    \includegraphics[width=0.5\columnwidth]{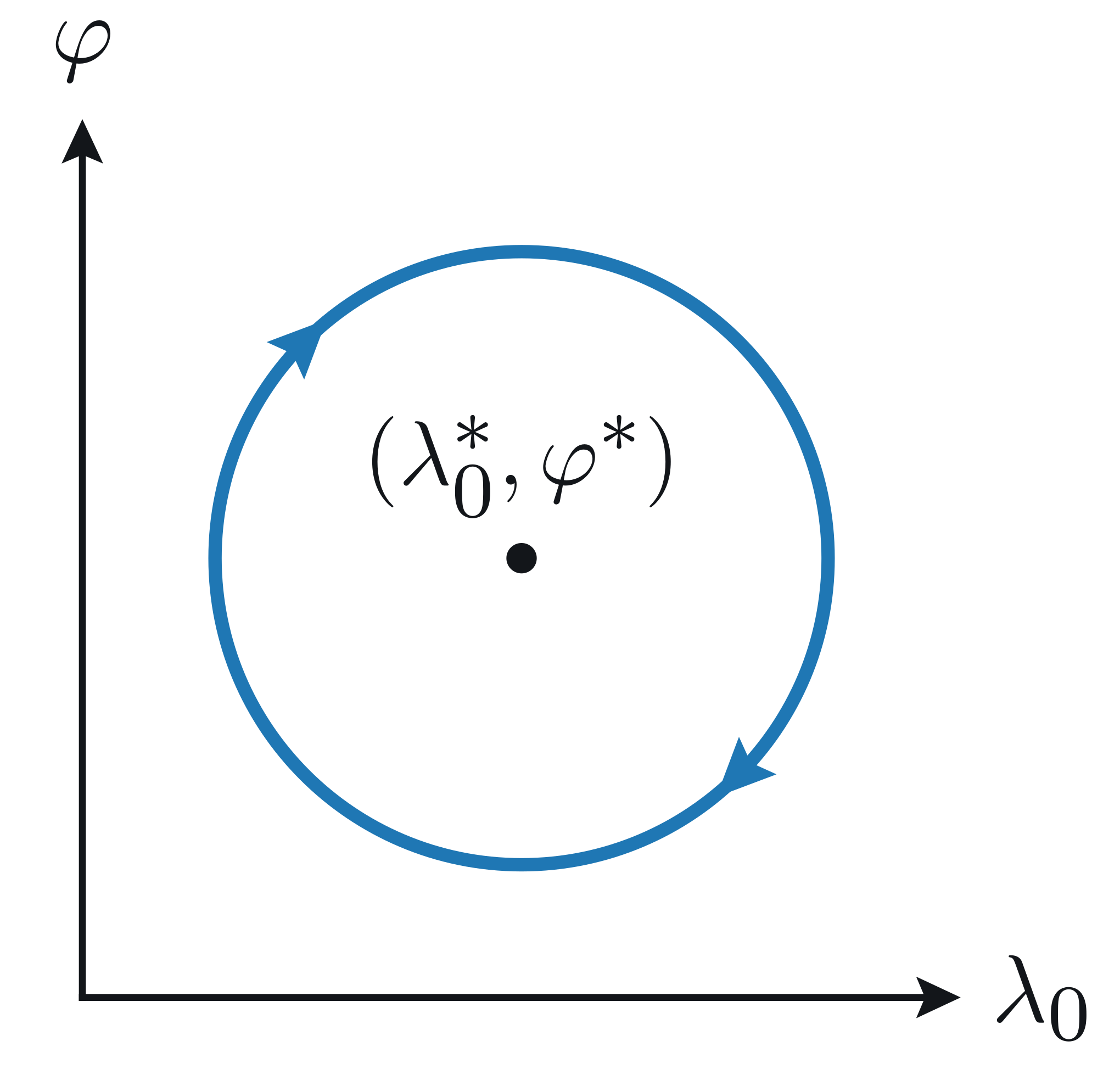}
    \caption{Pumping trajectory in the $\{\lambda_0,\varphi\}$ parameter space during one cycle of period $T_p$, forming a closed loop around $(\lambda_0^*,\varphi^*)$.}
    \label{fig:pumping_protocol}
\end{figure}

\section{Geometrical pumping}\label{app:pumping}

Slow cyclic variation of the driving parameters provides a route to geometrical pumping in the Floquet-engineered ladder~\cite{Lu.PRL.2016}.
Its experimental implementation requires an initial quasimomentum distribution that supports an appreciable pumping response, suppression of heating and dynamical instability, and a pumping timescale compatible with both adiabatic following and the finite coherence time of the condensate.
Here we present the pumping protocol used in our numerical simulations and examine these requirements under realistic experimental conditions.

\subsection{Pumping protocol and quasimomentum distribution}\label{app:pumping_protocol}

We consider simultaneous cyclic variation of the AM strength and the relative drive phase according to
\begin{equation}\label{eq:protocol}
\begin{split}
\lambda_0(t) =&\; \lambda_0^* - 0.02\cos\left(2\pi t/T_p\right), \\
\varphi(t) =&\; \varphi^* + \frac{\pi}{4}\sin\left(2\pi t/T_p\right).
\end{split}
\end{equation}
The parameters $\{\lambda_0,\varphi\}$ trace a closed loop centered at $(\lambda_0^*,\varphi^*)$ over one pumping period $T_p$, as illustrated in Fig.~\ref{fig:pumping_protocol}.
In the simulations considered here, $\lambda_0^*$ ranges from $0.05$ to $0.12$, $\varphi^*=\pi/2$, and $T_p=1000\,T$, where $T=h/(9.187\,E_R)$ is the driving period and $E_R$ is the lattice recoil energy.

\begin{figure}[t]
    \centering
    \includegraphics[width=\columnwidth]{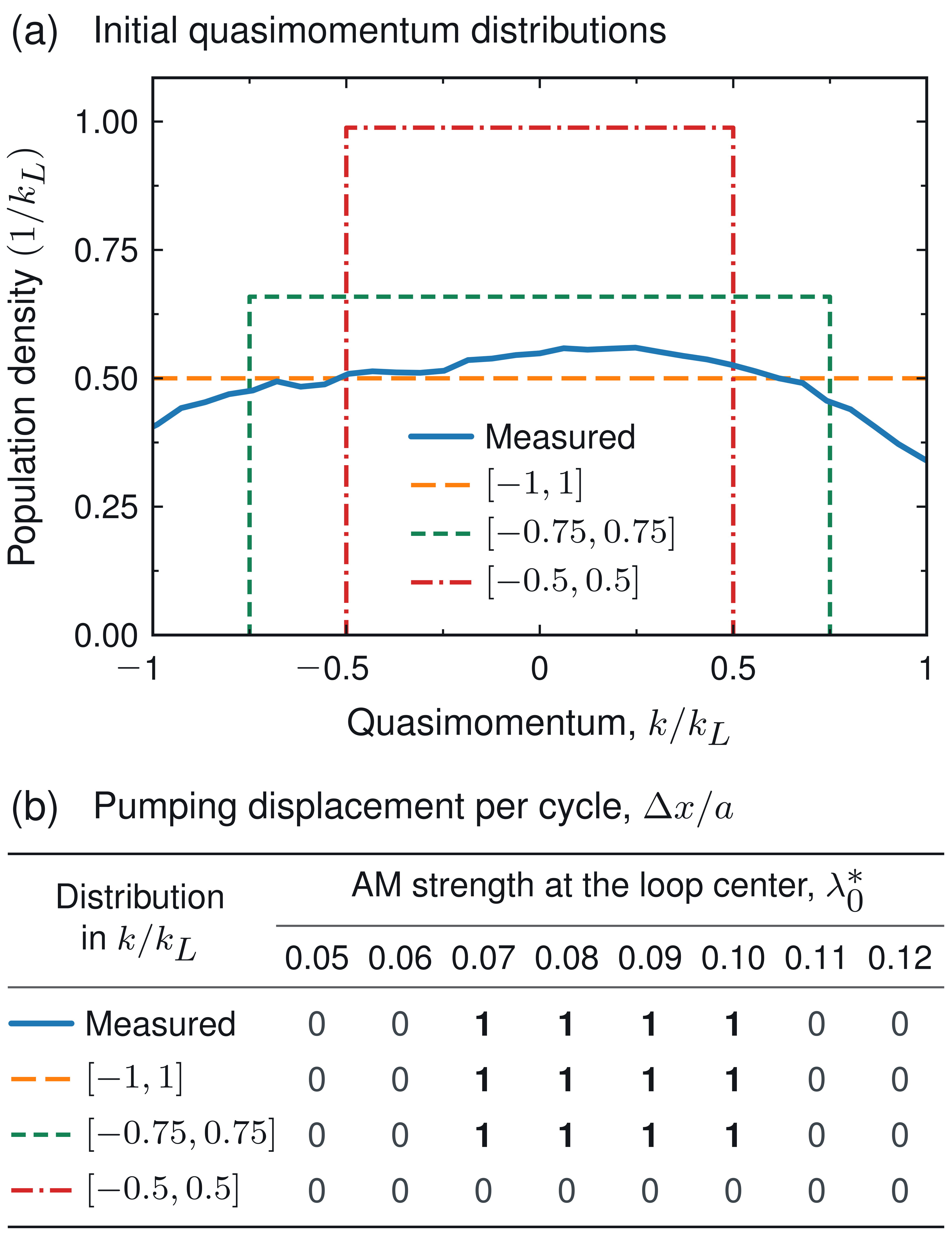}
    \caption{
    Effect of the initial quasimomentum distribution on the pumping response.
    (a) The solid blue curve shows the measured quasimomentum distribution of the condensate.
    The uniform model distributions are supported on $k/k_L\in[-1,1]$ (orange long-dashed line), $[-0.75,0.75]$ (green short-dashed line), and $[-0.5,0.5]$ (red dash-dotted line).
    (b) The table lists the calculated pumping displacement $\Delta x/a$ after one cycle of the protocol in Eq.~(\ref{eq:protocol}) for each distribution and each value of $\lambda_0^*$.
    Here, $\Delta x/a=1$ denotes displacement by one lattice site per cycle.
    The measured distribution and the two broader model distributions yield similar responses, whereas the narrower model distribution suppresses the pumping response for this protocol.
    }
    \label{fig:qdist}
\end{figure}

A first requirement concerns the quasimomentum distribution of atoms in the initial ground band.
For the protocol considered here, an extremely narrow distribution around $k=0$ can strongly suppress the pumping response because the geometrical contribution depends on which quasimomentum states are occupied.
To evaluate this effect, we compare numerical pumping displacements for the measured distribution and uniform model distributions supported on $k/k_L\in[-1,1]$, $[-0.75,0.75]$, and $[-0.5,0.5]$, where $k_L=\pi/a$.
The distributions and the corresponding displacements are shown in Fig.~\ref{fig:qdist}.
The two broader model distributions yield nearly identical responses, with a finite displacement for the sampled values of $\lambda_0^*$ between $0.07$ and $0.10$.
The narrower distribution centered at $k=0$ shows essentially no pumping response over the parameter range considered.
The measured distribution yields displacements consistent with those of the broader model distributions.
These results indicate that the measured quasimomentum spread is sufficiently broad to support a finite geometrical pumping response for this protocol and is therefore not expected to be the primary limiting factor.

\subsection{Heating and dynamical instability}\label{app:pumping_stability}

\begin{figure}[t]
    \centering
    \includegraphics[width=\columnwidth]{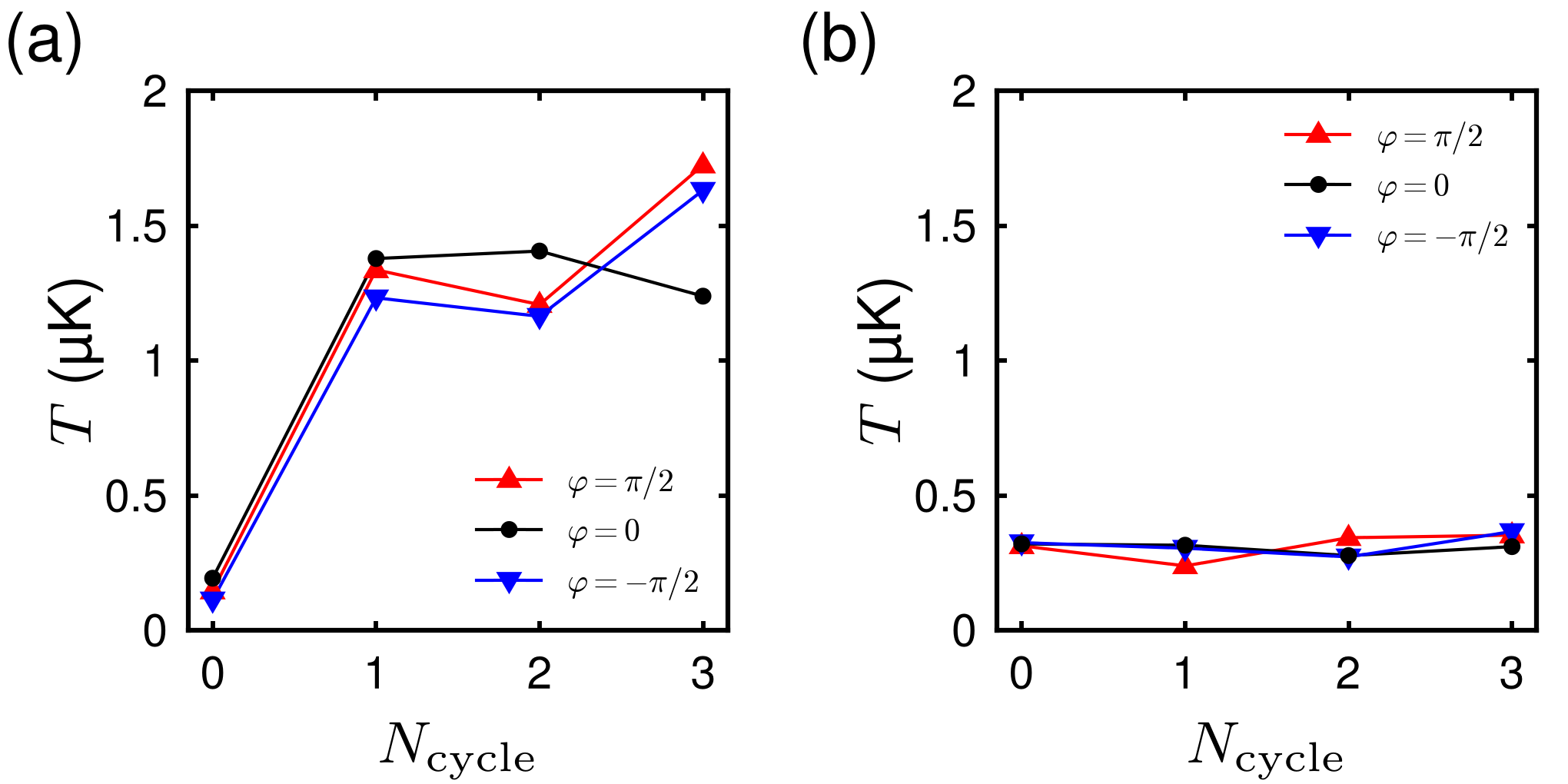}
    \caption{
    Heating during repeated modulation cycles.
    The temperature $T$ is measured as a function of the number of modulation cycles $N_{\mathrm{cycle}}$ for three relative drive phases $\varphi$.
    Red upward-pointing triangles, black circles, and blue downward-pointing triangles correspond to $\varphi=\pi/2$, $0$, and $-\pi/2$, respectively.
    Lines connect successive measurements.
    (a) For strong PM ($\phi_0=0.1\pi$), the temperature exceeds $1~\mu$K after a single modulation cycle for all three relative drive phases.
    (b) For weaker PM ($\phi_0=0.05$), the temperature remains nearly constant over the measured interval, indicating substantially reduced heating.
    }
    \label{fig:heating}
\end{figure}

A more stringent constraint arises from heating and dynamical instability induced by lattice modulation.
Figure~\ref{fig:heating} shows the measured temperature evolution during repeated modulation cycles.
For strong PM ($\phi_0=0.1\pi$), the temperature rises rapidly from approximately $0.1$--$0.2~\mu$K to $1.2$--$1.4~\mu$K after a single modulation cycle~[Fig.~\ref{fig:heating}(a)].
This rapid heating reduces the available coherence time and can ultimately destroy the condensate.
For weaker PM, with $\phi_0=0.05$, the temperature remains nearly constant over the measured interval.
These observations favor weaker PM for limiting heating during a pumping sequence.

For repulsively interacting condensates, negative band curvature can give rise to modulational instability, characterized by the exponential growth of small fluctuations~\cite{WuNiu.PRA.2001,Fallani.PRL.2004}.
In a periodically driven lattice, this mechanism can become relevant when the condensate samples regions of negative effective mass during the drive~\cite{DiCarli.PRR.2023}.
Periodic driving can also induce parametric instabilities through resonant amplification of Bogoliubov excitations~\cite{Lellouch.PRX.2017,Wintersperger.PRX.2020}.
Both mechanisms can contribute to the instability of a driven condensate, with their relative importance depending on the drive parameters and the occupied states~\cite{DiCarli.PRR.2023}.
Such instabilities can deplete the condensate and limit the coherence time available for pumping, placing an additional constraint on the modulation strengths and the pumping trajectory.

\subsection{Adiabaticity and timescale constraints}\label{app:pumping_timescales}

Another necessary condition concerns the relation between the pumping period and the Rabi oscillation periods associated with the interleg couplings.
For adiabatic pumping, the modulation parameters must vary slowly compared with the characteristic population-exchange dynamics between the two legs.
We therefore require the pumping period to be sufficiently long compared with the relevant Rabi oscillation periods.
This timescale separation can be increased either by lengthening the pumping period or by shortening the Rabi periods.

The pumping period cannot, however, be increased arbitrarily because the cycle must be completed within the finite coherence time of the condensate.
Shortening the Rabi periods requires stronger interleg couplings and hence larger modulation amplitudes in the parameter regime considered here.
This requirement competes directly with the heating and stability constraints discussed above, since stronger modulation can increase heating and dynamical instability.
Conversely, weaker modulation favors condensate stability but lengthens the Rabi periods and consequently requires slower pumping.

Taken together, these considerations reveal a trade-off between the timescale separation required for adiabatic pumping and the stability of the condensate.
Satisfying these requirements simultaneously restricts the experimentally accessible parameter window in the present bosonic system.
The modulation amplitudes and pumping period must therefore be chosen together so that the cycle is slow compared with the relevant Rabi oscillations yet short compared with the available coherence time.
These necessary conditions provide practical guidelines for implementing geometrical pumping in the Floquet-engineered ladder.

% \clearpage

%\begin{references}
%\end{references}

\bibliography{references}

\end{document}